\documentclass{article}
\usepackage{amssymb}
\usepackage{latexsym}
\usepackage{amsmath,amsthm,amssymb}
\usepackage{amsfonts}

\usepackage{graphicx}
\usepackage{float}
\usepackage{booktabs}

\newtheorem{thm}{Theorem}[section]
\newtheorem{lem}[thm]{Lemma}
\newtheorem{pro}[thm]{Proposition}

\theoremstyle{definition}
\newtheorem{defn}[thm]{Definition}
\newtheorem{exa}[thm]{Example}
\newtheorem{rem}[thm]{Remark}

\usepackage{graphicx} 
\begin{document}
\title{The notion and some application of $\boldsymbol{\alpha}$-normal distributions}
\author{
Urszula Ostaszewska$^{1}$,  Krzysztof Zajkowski$^{2}$ \footnote{Corresponding author}
\\[4mm]
$^{1}$ Faculty of Mathematics, University of Bialystok\\
\texttt{uostasze@math.uwb.edu.pl} \\
$^{2}$  Faculty of Mathematics, University of Bialystok \\
\texttt{kryza@math.uwb.edu.pl}
}

\maketitle

\begin{abstract}
In this article, we present the definition of the multivariate $\boldsymbol{\alpha}$-normal distribution. Random vectors from such distributions are signed power-law transformations of Gaussian random vectors. For parameters $\alpha_i$ equal to 2, we obtain the classical multivariate normal distributions. This power transformation allows us 
to model the "heaviness" of tails of marginal distributions. This is important for describing real-world phenomena. We present an application of $\alpha$-normal distributions to the analysis of daily returns of four selected financial assets. The parameters of the univariate $\alpha$-normal distribution are estimated for annual samples from 2018 to 2026 and compared with the classical normal distribution using goodness-of-fit tests. The results indicate that the $\boldsymbol{\alpha}$-normal model often provides a better fit to empirical return distributions. A multivariate example based on daily returns from the first half of 2026 is also presented to illustrate the incorporation of dependencies between assets.

\end{abstract}
\section{Introduction}
Several types of generalization of the normal distribution can be distinguished. For example, the first one is the exponential power distribution, a comprehensive description of which can be found in \cite{Nad}. The second is the log-normal distribution, but in the form presented by the authors in 
\cite[Appendix 8]{HosWal}. Another example is the skew distributions;  
see, e.g. \cite{Hag}. 
The above probability distributions become normal distributions for certain parameter values. 

One can also indicate other distributions related to the normal distribution, such as classical log-normal, folded normal, and inverse normal distributions but unlike the above mentioned generalizations these do not include the normal distribution as the special case.

In this paper, we would like to present the signed power transformation $\operatorname{sgn}(x)|x|^{2/\alpha}$ of the normal distribution, which will be related, in some sense, to the Weibull distribution. 
Recall that 
the two-parameter Weibull distribution with the shape parameter $\alpha$ and the scale parameter $\lambda$  can be introduced by 
the power transformation $\lambda x^{1/\alpha}$; compare \cite[Ch.8]{JKBal}. 
For the same value of the shape parameter $\alpha$ both these distributions have the same order of tail decay (see \cite{Zaj1}).

Some signed power transformations were introduced by Bickel and Doksum in \cite{BDo} and then used by Yeo and Johnson in \cite{YJo} to improve given statistical data of normality or symmetry.

Balakrishnan and Kocherlakota in \cite{BalKo} used the double Weibull distribution to investigate its order statistics. Observe that the 
double Weibull distribution is the signed power transformation $\operatorname{sgn}(x)|x|^{1/\alpha}$ of the Laplace distribution,
but we emphasize that  no parameter $\alpha$ does, so it becomes a normal distribution. 
Although the double Weibull distribution has an explicit distribution function, our approach--this signed power transformation of the normal distribution--allows the use of all statistical tools for normal data processing after preliminary data processing. In our opinion, this is the primary advantage of the approach presented in this paper.


Our primary practical goal is to adapt the shape parameter $\alpha$ to the statistical data. In the last section we present the use of $\boldsymbol{\alpha}$-normal distributions in the analysis of daily returns of four selected financial assets. Using the approach presented in \cite{HUBO}, the parameters of 
the univariate $\alpha$-normal distribution are estimated for successive annual samples of daily returns from 2018 to 2026. The proposed model is compared with the classical normal distribution using goodness-of-fit tests, including the Shapiro--Wilk and Anderson--Darling tests. The 
results show that the univariate $\alpha$-normal distribution provides a better description of the empirical return distributions in many cases. Additionally, a multivariate example based on daily returns from the first half of 2026 is presented, in which Pearson correlation and covariance matrices are estimated to illustrate how the dependency structure between the analyzed assets can be incorporated into the multivariate $\boldsymbol{\alpha}$-normal framework.



\section{The notion of $\boldsymbol{\alpha}$-normal distribution}
Let us start by introducing the auxiliary function $f_\alpha : \mathbb{R} \mapsto \mathbb{R}$ and presenting its properties. Let 
$$
f_\alpha(x) := \operatorname{sgn}(x)|x|^\frac{2}{\alpha}\quad (\alpha>0),
$$
where $\operatorname{sgn}(x)=x/|x|$ if $x \neq 0$ and $\operatorname{sgn}(0)=0$. Note that $f_\alpha : \mathbb{R} \mapsto \mathbb{R}$ is an odd bijection for any $\alpha>0$.
In the following lemma, we present the properties of the inverse function of $f_{\alpha}$.
\begin{lem} 
\label{f}
\begin{enumerate}
\item $f_\alpha^{-1}$ is an odd function;
\item $f_\alpha^{-1}(y)=\operatorname{sgn}(y)|y|^{\frac{\alpha}{2}}$;
\item $\frac{d}{dy} f_\alpha^{-1}(y)= \frac{\alpha}{2} |y|^{\frac{\alpha}{2}-1}.$
\end{enumerate}
\end{lem} 

\begin{proof} 
ad 1. By the oddity of the function  $f_\alpha$ we get $$f_\alpha^{-1}(-y)=f_\alpha^{-1}(-f_\alpha(f_\alpha^{-1}(y)))=f_\alpha^{-1}(f_\alpha(-f_\alpha^{-1}(y)))=-f_\alpha^{-1}(y).$$ 
ad 2. Let $x>0$ then $f_\alpha(x)=x^\frac{2}{\alpha}$. This implies that for $y>0$ we have $f_\alpha^{-1}(y)=y^\frac{\alpha}{2}$, since $f^{-1}$ is odd, we get  
$f_\alpha^{-1}(y)=\operatorname{sgn}(y)|y|^{\frac{\alpha}{2}}$. \\
ad 3. We use the fact that $\frac{d}{dy} f_\alpha^{-1}(y)$ is an even function, as a derivative of an odd function. For $y>0$ we have $\frac{d}{dy}f_\alpha^{-1}(y)=\frac{d}{dy}(y^{\frac{\alpha}{2}})=\frac{\alpha}{2}y^{\frac{\alpha}{2}-1}$, which consequently gives us $\frac{d}{dy}f_\alpha^{-1}(y)=\frac{\alpha}{2}|y|^{\frac{\alpha}{2}-1}.$
\end{proof}
Let us now define the signed power transformation of a standard normal random variable.
\begin{defn}
Let $Z$ be the standard normal distributed random variable and $\alpha$ be a positive number.
We denote by $Z_\alpha$  the random variable $f_\alpha(Z)=\operatorname{sgn}(Z)|Z|^{2/\alpha}$, i.e. $Z_\alpha=\operatorname{sgn}(Z)|Z|^{2/\alpha}$.
Equivalently, $Z_\alpha$ can be defined as a random variable such that $f_\alpha^{-1}(Z_\alpha)\sim\mathcal{N}(0,1)$.
We call $Z_\alpha$  the \emph{ model $\alpha$-normal ($\alpha$-{\it Gaussian}) random variable}.
\end{defn}
\begin{rem}
 Observe that $\mathbb{E}Z_\alpha=\mathbb{E}\big(\operatorname{sgn}(Z)|Z|^{2/\alpha}\big)=0$ and 
$$
Var(Z_\alpha)=Var\big(f_\alpha(Z)\big)=Var\big(\operatorname{sgn}(Z)|Z|^{2/\alpha}\big)=\mathbb{E}|Z|^{4/\alpha}=
\frac{2^{2/\alpha}}{\sqrt{\pi}}\Gamma\Big(\frac{2}{\alpha}+\frac{1}{2}\Big),
$$
where $\Gamma$ is the gamma function.
\end{rem}

The following proposition characterizes the distribution function (d.f.) and the probability density function (p.d.f.) of the model $\alpha$-normal random variable.

\begin{pro}
\label{cdf}
i) The distribution function $\Phi_\alpha$ of $Z_\alpha$ is of the form
$$
\Phi_\alpha(x)=\Phi\big(f_\alpha^{-1}(x)\big)=\Phi\big(\operatorname{sgn}(x)|x|^{\alpha/2}\big),
$$
where $\Phi$ is the standard normal distribution function.\\
ii) The probability density function $\varphi_\alpha$ of $Z_\alpha$ is of the form
$$
\varphi_\alpha(x)=\frac{\alpha}{2\sqrt{2\pi}}|x|^{\alpha/2-1}\exp(-|x|^{\alpha}/2).
$$
\end{pro}
\begin{proof}
By virtue of Conditions 1 and 2 of Lemma \ref{f}, the distribution function  of the $\alpha$-Gaussian random variable $Z_\alpha$
has the form
\begin{eqnarray*} 
\Phi_\alpha(x)&=&\mathbb{P}(Z_{\alpha}\leq x)=\mathbb{P}(f_\alpha(Z)\leq x)=\mathbb{P}(Z\leq f_\alpha^{-1}(x))\\
\; &=& \Phi\big(f_\alpha^{-1}(x)\big)=\Phi\big(\operatorname{sgn}(x)|x|^{\alpha/2}\big).   
\end{eqnarray*}
For the second part, by Condition 3 of Lemma \ref{f}, we obtain
 density function $\varphi_\alpha=\Phi^\prime_\alpha$ 
as in  the assertion.
\end{proof}
\begin{rem}
The description of the density function and the graphs for  the sample values of $\alpha$ can be found in the preprint \cite{Zaj1}.   
\end{rem}

\begin{defn}\label{def_alfa_normal}
Let $\alpha,\sigma>0$  and $\mu\in\mathbb{R}$. We define the (general) \emph{$\alpha$-normal random variable}   $X$ as $f_\alpha(\sigma Z)+\mu$.
In other words, $X$ is the random variable such that $f_\alpha^{-1}(X-\mathbb{E}X)\sim \mathcal{N}(0,\sigma^2)$ ($\mathbb{E}X=\mu$, of course).
\end{defn}

Note that 
$$
Var(X)=\sigma^{4/\alpha}Var\big(Z_\alpha\big)=
\frac{(2\sigma^2)^{2/\alpha}}{\sqrt{\pi}}\Gamma\Big(\frac{2}{\alpha}+\frac{1}{2}\Big)
$$
and only for $\alpha=2$ the variance $Var(X)=\sigma^2$. If $\alpha\neq 2$ then $\sigma$ is some scaling parameter.
Moreover, by the above Proposition, we immediately find that the d.f. $\Phi_{\alpha,\sigma,\mu}$ of $X$: 
$$
\Phi_{\alpha,\sigma,\mu}(x)=\Phi\biggl(\frac{f_\alpha^{-1}(x-\mu)}{\sigma}\biggr)=
\Phi\biggl(\frac{\mathrm{sgn}(x-\mu)|x-\mu|^{\alpha/2}}{\sigma}\biggr)
$$
 p.d.f. $\varphi_{\alpha,\sigma,\mu}$ of $X$ is of the form
$$
\varphi_{\alpha,\sigma,\mu}(x)=\frac{\alpha}{2\sqrt{2\pi}\sigma}|x-\mu|^{\frac{\alpha}{2}-1}\exp\left(-\frac{|x-\mu|^\alpha}{2\sigma^2}\right).
$$ 

We now proceed to define the multivariate $\boldsymbol{\alpha}$-normal distribution.

\begin{defn}\label{def_multi_alfa_norm}
 Let $\boldsymbol{Z}=(Z_1,Z_2,...,Z_d)^T$ be a normal random vector with normal standard coordinates that are not assumed to be independent, i.e., 
$\boldsymbol{Z}\sim\mathcal{N}({\bf 0},\Sigma)$, $Z_i\sim\mathcal{N}(0,1)$ and $\Sigma$ is the correlation matrix of $\boldsymbol{Z}$. 
Let 
$\boldsymbol{\alpha} = (\alpha_1, \dots, \alpha_d)^T\in \mathbb{R}^d_+$ be a vector of positive shape parameters, 
$\boldsymbol{\sigma} = diag(\sigma_1, \dots, \sigma_d)$ a diagonal matrix with positive entries on the diagonal
and $\boldsymbol{\mu} = (\mu_1, \dots, \mu_d)^T\in \mathbb{R}^d$. 
Let $f_{\boldsymbol{\alpha}}(\boldsymbol{x})$ denote the vector function $\big(f_{\alpha_i}(x_i)\big)_{i=1}^d=\big(\operatorname{sgn}(x_i)|x_i|^{2/\alpha_i}\big)_{i=1}^d$.
Define the $\boldsymbol{\alpha}$-\emph{normal random vector} $\boldsymbol{X}$ as 
$f_{\boldsymbol{\alpha}}(\boldsymbol{\boldsymbol{\sigma}Z})+\boldsymbol{\mu}=\big(f_{\alpha_i}(\sigma_iZ_i)+\mu_i\big)_{i=1}^d$. 
\end{defn}
Assume that $\det\Sigma>0$. Recall that then the density function $\varphi_\Sigma$ of $\bf{Z}$ has the form
\begin{equation}
    \varphi_\Sigma(\mathbf{z}) = \frac{1}{\sqrt{(2\pi)^d \det(\Sigma)}} \exp\left( -\frac{1}{2} \mathbf{z}^T \Sigma^{-1} \mathbf{z} \right).
\end{equation}
By ${\bf \Phi}_\Sigma$ we denote the distribution function of $\bf{Z}$ and by ${\bf \Phi}_{\Sigma,\boldsymbol{\alpha}}$ the d.f. of 
the \emph{model multivariate $\boldsymbol{\alpha}$-normal distribution} of the random vector 
$\boldsymbol{Z}_{\boldsymbol{\alpha}}=\big(f_{\alpha_i}(Z_i)\big)_{i=1}^d$. 
\begin{pro}
\label{jdf}
i) The joint distribution function ${\bf \Phi}_{\Sigma,\boldsymbol{\alpha}}$ of the model multivariate $\boldsymbol{\alpha}$-normal distribution is of the form
$$
{\bf \Phi}_{\Sigma,\boldsymbol{\alpha}}(x_1,...,x_d)={\bf \Phi}_\Sigma\big(\operatorname{sgn}(x_1)|x_1|^{\alpha_1/2},...,\operatorname{sgn}(x_d)|x_d|^{\alpha_d/2}\big).
$$
ii) The density function of the multivariate $\boldsymbol{\alpha}$-normal distribution is
$$
\boldsymbol{\varphi}_{\Sigma,\boldsymbol{\alpha}}(x_1,...,x_d)=\frac{1}{2^d} \prod_{i=1}^d\alpha_i|x_i|^{\alpha_i/2-1}\boldsymbol{\varphi}_\Sigma\big(\operatorname{sgn}(x_1)|x_1|^{\alpha_1/2},...,\operatorname{sgn}(x_d)|x_d|^{\alpha_d/2}\big),
$$
where $\boldsymbol{\varphi}_\Sigma$ is the density function of $\mathcal{N}({\bf 0},\Sigma)$ distribution. 
\end{pro}
\begin{proof}
By virtue of Lemma \ref{f} we get
\begin{eqnarray*}
{\bf \Phi}_{\Sigma,\boldsymbol{\alpha}}(x_1,...,x_d)&=& \mathbb{P}\big(f_{\alpha_1}(Z_1)\le x_1,\dots,f_{\alpha_d}(Z_d)\le x_d\big) 
=\mathbb{P}\big(Z_1\le f_{\alpha_1}^{-1}(x_1),\dots,Z_d\le f_{\alpha_d}^{-1}(x_d)\big)\\
\; &=&{\bf \Phi}_\Sigma\big(\operatorname{sgn}(x_1)|x_1|^{\alpha_1/2},\dots,\operatorname{sgn}(x_d)|x_d|^{\alpha_d/2}\big)
\end{eqnarray*}
and, for the second part,
\begin{eqnarray*}
\boldsymbol{\varphi}_{\Sigma,\boldsymbol{\alpha}}(x_1,\dots,x_d)&=&\frac{\partial^d }{\partial x_1\ldots\partial x_d}
{\bf \Phi}_\Sigma\big(\operatorname{sgn}(x_1)|x_1|^{\alpha_1/2},\dots,\operatorname{sgn}(x_d)|x_d|^{\alpha_d/2}\big)\\
&=&\frac{1}{2^d}\prod_{i=1}^{d}\alpha_i|x_i|^{\frac{\alpha_i}{2}-1}\boldsymbol{\varphi}_{\Sigma}\big(\operatorname{sgn}(x_1)|x_1|^{\frac{\alpha_1}{2}},\dots,\operatorname{sgn}(x_d)|x_d|^{\frac{\alpha_d}{2}}\big) .
\end{eqnarray*}
\end{proof}
\begin{rem}
 We emphasize that $\boldsymbol{\alpha}$-normal distributions are examples of meta-Gaussian distributions; that is, they are composites of Gaussian copulas with, in this case, univariate $\alpha_i$-normal distributions, $i=1,\dots, d$.
 Recall that the Gaussian copula $C^{Gauss}_\Sigma$ with the correlation matrix $\Sigma$ is defined as
$$
C^{Gauss}_\Sigma(u_1,...,u_d)={\bf \Phi}_\Sigma(\Phi^{-1}(u_1),...,\Phi^{-1}(u_d)),
$$ 
where ${\bf \Phi}_\Sigma$ is the d.f. of the $\mathcal{N}({\bf 0},\Sigma)$ distribution;
see \cite[(5.9)]{MFE} for example. 

By Sklar's Theorem and  Proposition \ref{cdf} we get
\begin{eqnarray*}
{\bf \Phi}_{\Sigma,\boldsymbol{\alpha}}(x_1,...,x_d)&=&C^{Gauss}_\Sigma\big(\Phi_{\alpha_1}(x_1),...,\Phi_{\alpha_d}(x_d)\big)=
C^{Gauss}_\Sigma\big(\big(\Phi(\operatorname{sgn}(x_1)|x_1|^{\alpha_1/2}\big),\dots,\big(\Phi(\operatorname{sgn}(x_d)|x_d|^{\alpha_d/2}\big)\Big)\\
\; &=& {\bf \Phi}_\Sigma\Big(\Phi^{-1}\big(\Phi(\operatorname{sgn}(x_1)|x_1|^{\alpha_1/2}\big),...,\Phi^{-1}\big(\Phi(\operatorname{sgn}(x_d)|x_d|^{\alpha_d/2}\big)\Big)\\
\; &=&{\bf \Phi}_\Sigma\big(\operatorname{sgn}(x_1)|x_1|^{\alpha_1/2},...,\operatorname{sgn}(x_d)|x_d|^{\alpha_d/2}\big)
\end{eqnarray*}
- which is consistent with the result of the above proposition.
\end{rem}
\begin{exa}
Recall that the standard bivariate normal density function $\boldsymbol{\varphi}_\rho$ with the correlation
coefficient $\rho\in(-1,1)$ is of the form
\begin{eqnarray*}
\boldsymbol{\varphi}_\rho(x,y):=\frac{1}{2\pi\sqrt{1-\rho^2}}\exp\Big(-\frac{1}{2(1-\rho)^2}\big[x^2-2\rho xy+y^2\big]\Big).
\end{eqnarray*}
Let $\boldsymbol{\alpha}:=(\alpha_1,\alpha_2)$. By the above proposition, the  bivariate $\boldsymbol{\alpha}$-normal density function 
$\boldsymbol{\varphi}_{\rho,\alpha}$ with the  
correlation coefficient $\rho$ takes the form
\begin{eqnarray*}
\boldsymbol{\varphi}_{\rho,\boldsymbol{\alpha}}(x,y)&=&\frac{\alpha_1\alpha_2}{4}|x|^{\frac{\alpha_1}{2}-1}|y|^{\frac{\alpha_2}{2}-1}
\boldsymbol{\varphi}_{\rho}\big(\operatorname{sgn}(x)|x|^{\alpha_1/2},\operatorname{sgn}(y)|y|^{\alpha_2/2}\big)\\
\;&=&\frac{\alpha_1\alpha_2}{8\pi\sqrt{(1-\rho^2)}}|x|^{\frac{\alpha_1}{2}-1}|y|^{\frac{\alpha_2}{2}-1}\exp\Big(-\frac{1}{2(1-\rho)^2}\big[|x|^{\alpha_1}-2\rho \operatorname{sgn}(xy)|x|^{\alpha_1/2}|y|^{\alpha_2/2}+|y|^{\alpha_2}\big]\Big).
\end{eqnarray*}

\end{exa}

By virtue of Proposition \ref{jdf}, we immediately find that the d.f. $\Phi_{\Sigma,\boldsymbol{\alpha},\boldsymbol{\sigma},\boldsymbol{\mu}}$ of the general  multivariate $\boldsymbol{\alpha}$-normal distribution is 
$$
\Phi_{\Sigma,\boldsymbol{\alpha},\boldsymbol{\sigma},\boldsymbol{\mu}}(x_1,\dots,x_d)=
{\bf \Phi}_\Sigma\Big(\frac{\operatorname{sgn}(x_1-\mu_1)|x_1-\mu_1|^{\alpha_1/2}}{\sigma_1},...,
\frac{\operatorname{sgn}(x_d-\mu_d)|x_1-\mu_d|^{\alpha_d/2}}{\sigma_d}\Big)
$$
and its p.d.f.
$$
\boldsymbol{\varphi}_{\Sigma,\boldsymbol{\alpha},\boldsymbol{\sigma},\boldsymbol{\mu}}(x_1,...,x_d)=
\frac{1}{2^d} \prod_{i=1}^d\frac{\alpha_i}{\sigma_i}|x_i-\mu_i|^{\alpha_i/2-1}\boldsymbol{\varphi}_\Sigma
\Big(\frac{\operatorname{sgn}(x_1-\mu_1)|x_1-\mu_1|^{\alpha_1/2}}{\sigma_1},...,
\frac{\operatorname{sgn}(x_d-\mu_d)|x_d-mu_d|^{\alpha_d/2}}{\sigma_d}\Big).
$$

We will now determine the general form of the covariance and correlation matrices of $\boldsymbol{\alpha}$-normal random vectors 
$(X_i)_i^d$.
For $X_i=f_{\alpha_i}(\sigma_iZ_i)+\mu_i$, where $f_{\alpha_i}(x)=\operatorname{sgn}(x)|x|^{2/\alpha_i}$, we have 
$\mathbb{E}f_{\alpha_i}(\sigma_iZ_i)=0$ and 
\begin{eqnarray*}
 Cov(X_i,X_j) & = & Cov\big(f_{\alpha_i}(\sigma_i Z_i),f_{\alpha_j}(\sigma_j Z_j)\big)  \\
 \; &=& Cov\big(\operatorname{sgn}(\sigma_iZ_i)|\sigma_iZ_i|^{2/\alpha_i},
 \operatorname{sgn}(\sigma_jZ_j)|\sigma_jZ_j|^{2/\alpha_j}\big)\\
 \; &=& \mathbb{E}\big(\operatorname{sgn}(\sigma_iZ_i)|\sigma_iZ_i|^{2/\alpha_i}
 \operatorname{sgn}(\sigma_jZ_j)|\sigma_jZ_j|^{2/\alpha_j}\big)\\
 \; &=&\sigma_i^{2/\alpha_i}\sigma_j^{2/\alpha_j}\mathbb{E}\big(\operatorname{sgn}(Z_iZ_j)|Z_i|^{2/\alpha_i}|Z_j|^{2/\alpha_j}\big).
\end{eqnarray*}
The correlation coefficients are of the form
\begin{eqnarray*}
\rho_{ij} &=& \frac{Cov(X_i,X_j)}{\sqrt{Var(X_i)Var(X_j)}}\\
\;&=& \frac{\sigma_i^{2/\alpha_i}\sigma_j^{2/\alpha_j}\mathbb{E}\big(\operatorname{sgn}(Z_iZ_j)|Z_i|^{2/\alpha_i}|Z_j|^{2/\alpha_j}\big)}{\sqrt{\sigma_i^{4/\alpha_i}Var\big(Z_{\alpha_i}\big)\sigma_j^{4/\alpha_j}Var\big(Z_{\alpha_j}\big)}}\\
\; &=& \frac{\mathbb{E}\big(\operatorname{sgn}(Z_iZ_j)|Z_i|^{2/\alpha_i}|Z_j|^{2/\alpha_j}\big)}
{\frac{2^{2/\alpha_i+2/\alpha_j}}{\sqrt{\pi}}\sqrt{\Gamma\Big(\frac{2}{\alpha_i}+\frac{1}{2}\Big)\Gamma\Big(\frac{2}{\alpha_j}+\frac{1}{2}\Big)}}.
\end{eqnarray*}

\section{An application}
Four financial instruments were selected for the analysis: Bitcoin (BTC), Ethereum (ETH), Gold futures (Gold), and the Dow Jones Industrial Average (DJIA). The study considered daily simple returns over the period from the beginning of 2018 to June 30, 2026. Daily closing prices were obtained from Yahoo Finance using the \texttt{quantmod} package in the \texttt{R} environment. The analysis was based on these financial instruments with the ticker symbols \texttt{BTC-USD}, \texttt{ETH-USD}, \texttt{GF=C}, and \texttt{\string^DJI}.

The parameters of the three-parameter $\alpha$-normal distribution were estimated using the Maximum Likelihood Estimation (MLE) method. Since analytical expressions for the estimators of these distribution parameters are not available, the estimation was carried out numerically using the \texttt{optim()} function in \texttt{R}, with the Nelder--Mead optimization algorithm. The distribution parameters were estimated separately for each calendar year, allowing changes in the distributional characteristics of the return series to be examined over time. The estimation results are reported in the four tables below (Tables \ref{tab:dj}--\ref{tab:eth}), each corresponding to one of the analyzed assets.

To assess the conformity of the analyzed data with the normal distribution, the Shapiro--Wilk (SW) and Anderson--Darling (AD) normality tests were performed. The corresponding \emph{p}-values for the empirical return series are reported in the columns denoted by SW$_{x}$ and AD$_{x}$.

Due to Definition~\ref{def_alfa_normal}, a sample $x_1,x_2,\ldots,x_n$ may be regarded as originating from an $\alpha$-normal distribution if the transformed sample
\[
y_{i}=\frac{1}{\sigma}f^{-1}_{\alpha}(x_{i}-\mu), \qquad i=1,\ldots,n,
\]
follows a normal distribution. This transformation may be interpreted as some \emph{$\alpha$-standardization}. The columns SW$_{y}$ and AD$_{y}$ contain the \emph{p}-values of the Shapiro--Wilk and Anderson--Darling tests computed for the $\alpha$-standardized return series. Comparing the test results before and after the transformation provides an assessment of how well the estimated $\alpha$-normal distribution captures the empirical distribution of financial returns.

\begin{table*}[ht]
\centering
\caption{Estimated parameters of the $\alpha$-normal distribution and $p$-values of the Shapiro--Wilk (SW) and Anderson--Darling (AD) normality tests for Dow Jones returns.}
\label{tab:dj}
\resizebox{\textwidth}{!}{
\begin{tabular}{cccrcccc}
\toprule
Year & $\hat{\alpha}$ & $\hat{\sigma}$ & $\hat{\mu}$ & SW$_x$ & SW$_y$ & AD$_x$ & AD$_y$ \\
\midrule
2018 & 1.5885 & 0.0245 & 0.0002 & $2.00\times10^{-7}$ & 0.0100 & $1.71\times10^{-8}$ & 0.0088 \\
2019 & 1.7543 & 0.0121 & 0.0003 & $3.93\times10^{-8}$ & $6.53\times10^{-5}$ & $8.41\times10^{-8}$ & 0.0017 \\
2020 & 1.4296 & 0.0527 & 0.0013 & $6.75\times10^{-15}$ & $3.32\times10^{-5}$ & $<2.2\times10^{-16}$ & $4.87\times10^{-4}$ \\
2021 & 1.9065 & 0.0092 & 0.0004 & 0.0017 & 0.0095 & 0.0018 & 0.0184 \\
2022 & 1.8244 & 0.0174 & 0.0000 & 0.2753 & 0.7954 & 0.0697 & 0.4695 \\
2023 & 1.9291 & 0.0084 & 0.0002 & 0.8018 & 0.9105 & 0.4894 & 0.7349 \\
2024 & 1.7018 & 0.0146 & 0.0004 & $5.97\times10^{-5}$ & 0.0686 & 0.0137 & 0.6027 \\
2025 & 1.5702 & 0.0234 & 0.0000 & $1.66\times10^{-14}$ & $3.13\times10^{-7}$ & $1.44\times10^{-11}$ & 0.0046 \\
2026 & 1.9170 & 0.0105 & 0.0002 & 0.0343 & 0.0770 & 0.0310 & 0.0785 \\
\bottomrule
\end{tabular}
}
\end{table*}

\begin{table*}[ht]
\centering
\caption{Estimated parameters of the $\alpha$-normal distribution and $p$-values of the Shapiro--Wilk (SW) and Anderson--Darling (AD) normality tests for Gold futures returns.}
\label{tab:gold}
\resizebox{\textwidth}{!}{
\begin{tabular}{cccrcccc}
\toprule
Year & $\hat{\alpha}$ & $\hat{\sigma}$ & $\hat{\mu}$ & SW$_x$ & SW$_y$ & AD$_x$ & AD$_y$ \\
\midrule
2018 & 1.7794 & 0.0103 & $-0.0005$ & $6.06\times10^{-5}$ & 0.0372 & $8.23\times10^{-5}$ & 0.0514 \\
2019 & 1.8842 & 0.0090 & 0.0000 & $5.01\times10^{-6}$ & $2.16\times10^{-4}$ & $2.15\times10^{-5}$ & 0.0018 \\
2020 & 1.5734 & 0.0291 & 0.0004 & $2.56\times10^{-9}$ & $8.44\times10^{-4}$ & $1.69\times10^{-10}$ & 0.0009 \\
2021 & 1.8719 & 0.0114 & $-0.0011$ & $8.19\times10^{-9}$ & $3.04\times10^{-7}$ & $7.86\times10^{-9}$ & $2.51\times10^{-6}$ \\
2022 & 1.9323 & 0.0108 & 0.0001 & 0.1537 & 0.3400 & 0.0376 & 0.1209 \\
2023 & 1.8625 & 0.0110 & $-0.0006$ & $2.65\times10^{-4}$ & 0.0124 & $2.45\times10^{-4}$ & 0.0160 \\
2024 & 1.9343 & 0.0105 & 0.0007 & $3.27\times10^{-6}$ & $8.94\times10^{-6}$ & $1.38\times10^{-4}$ & $4.00\times10^{-4}$ \\
2025 & 1.7355 & 0.0206 & 0.0019 & $3.04\times10^{-6}$ & 0.0042 & $9.36\times10^{-6}$ & 0.0315 \\
2026 & 1.8390 & 0.0268 & $-0.0004$ & $7.62\times10^{-6}$ & $3.11\times10^{-4}$ & 0.0066 & 0.0892 \\
\bottomrule
\end{tabular}
}
\end{table*}

\begin{table*}[ht]
\centering
\caption{Estimated parameters of the $\alpha$-normal distribution and $p$-values of the Shapiro--Wilk (SW) and Anderson--Darling (AD) normality tests for Bitcoin returns.}
\label{tab:btc}
\resizebox{\textwidth}{!}{
\begin{tabular}{cccrcccc}
\toprule
Year & $\hat{\alpha}$ & $\hat{\sigma}$ & $\hat{\mu}$ & SW$_x$ & SW$_y$ & AD$_x$ & AD$_y$ \\
\midrule
2018 & 1.5900 & 0.0813 & $-0.0011$ & $3.02\times10^{-6}$ & 0.1092 & $4.00\times10^{-8}$ & 0.0648 \\
2019 & 1.4714 & 0.0761 & $-0.0007$ & $3.23\times10^{-12}$ & $5.79\times10^{-4}$ & $<2.2\times10^{-16}$ & $4.29\times10^{-4}$ \\
2020 & 1.4643 & 0.0733 & 0.0003 & $<2.2\times10^{-16}$ & $2.39\times10^{-7}$ & $<2.2\times10^{-16}$ & 0.0010 \\
2021 & 1.8037 & 0.0624 & 0.0002 & 0.0076 & 0.1449 & 0.0473 & 0.3363 \\
2022 & 1.4990 & 0.0796 & $-0.0031$ & $1.27\times10^{-10}$ & 0.0028 & $1.65\times10^{-12}$ & 0.0211 \\
2023 & 1.5934 & 0.0533 & $-0.0037$ & $1.14\times10^{-11}$ & $8.55\times10^{-5}$ & $1.74\times10^{-11}$ & 0.0181 \\
2024 & 1.7837 & 0.0469 & 0.0026 & $4.65\times10^{-6}$ & $9.37\times10^{-4}$ & $8.45\times10^{-6}$ & 0.0017 \\
2025 & 1.9102 & 0.0286 & $-0.0008$ & 0.2170 & 0.6372 & 0.2428 & 0.6204 \\
2026 & 1.5414 & 0.0591 & $-0.0022$ & $1.08\times10^{-5}$ & 0.2043 & $2.88\times10^{-4}$ & 0.5035 \\
\bottomrule
\end{tabular}
}
\end{table*}

\begin{table*}[ht]
\centering
\caption{Estimated parameters of the $\alpha$-normal distribution and $p$-values of the Shapiro--Wilk (SW) and Anderson--Darling (AD) normality tests for Ethereum returns.}
\label{tab:eth}
\resizebox{\textwidth}{!}{
\begin{tabular}{cccrcccc}
\toprule
Year & $\hat{\alpha}$ & $\hat{\sigma}$ & $\hat{\mu}$ & SW$_x$ & SW$_y$ & AD$_x$ & AD$_y$ \\
\midrule
2018 & 1.6698 & 0.0880 & $-0.0009$ & $3.02\times10^{-6}$ & 0.0264 & $4.00\times10^{-8}$ & 0.0131 \\
2019 & 1.6175 & 0.0674 & $-0.0039$ & $3.84\times10^{-5}$ & 0.2360 & $8.41\times10^{-7}$ & 0.0841 \\
2020 & 1.4204 & 0.1105 & 0.0026 & $1.36\times10^{-13}$ & $3.64\times10^{-4}$ & $4.93\times10^{-16}$ & 0.0270 \\
2021 & 1.8103 & 0.0779 & 0.0098 & $6.65\times10^{-4}$ & 0.0557 & 0.0266 & 0.3019 \\
2022 & 1.5176 & 0.0946 & $-0.0020$ & $2.28\times10^{-9}$ & 0.0237 & $7.44\times10^{-8}$ & 0.2154 \\
2023 & 1.5564 & 0.0606 & $-0.0009$ & $4.17\times10^{-8}$ & 0.0385 & $8.95\times10^{-7}$ & 0.5704 \\
2024 & 1.6843 & 0.0626 & $-0.0006$ & $5.48\times10^{-8}$ & 0.0012 & $3.47\times10^{-8}$ & 0.0061 \\
2025 & 1.6902 & 0.0691 & 0.0003 & $4.06\times10^{-5}$ & 0.0299 & 0.0039 & 0.0978 \\
2026 & 1.6642 & 0.0608 & $-0.0044$ & $1.92\times10^{-5}$ & 0.0199 & $5.92\times10^{-6}$ & 0.0251 \\
\bottomrule
\end{tabular}
}
\end{table*}


The results obtained for daily returns in successive years show that the $\alpha$-standardization leads to a substantial increase in the \emph{p}-values of the normality tests. In many cases, the hypothesis of normality cannot be rejected after the transformation, whereas the original empirical return series frequently exhibit significant deviations  from normality.
These findings indicate that the proposed $\alpha$-normal model captures the distributional properties of financial returns more accurately than the classical Gaussian model. \\

The following example illustrates the estimation procedure for the multivariate $\alpha$-normal model using empirical financial data. Daily returns of four financial instruments observed during the first half of 2026 are considered. First, the Pearson correlation matrix is computed from the original data. Next, after applying the $\alpha$-standardization to each marginal distribution, the covariance matrix $\hat{\Sigma}$ and the corresponding correlation matrix are estimated. This example demonstrates how the dependence structure can be incorporated into the multivariate $\alpha$-normal framework.

\begin{exa}
For the data from the first half of 2026, the Pearson correlation 
matrix is calculated using the R environment. Table~\ref{tab:corr_simple} 
presents the correlation coefficients among the daily returns of the 
four analyzed financial instruments. The correlation coefficient between 
Bitcoin and Ethereum is close to 1, indicating a strong positive 
dependence between cryptocurrency returns, whereas the correlations 
with traditional assets are weaker.
\begin{table}[ht]
\centering
\caption{Pearson correlation matrix of daily returns for the first half of 2026.}
\label{tab:corr_simple}
\begin{tabular}{lrrrr}
\toprule
 & DJIA & GOLD & BTC & ETH \\
\midrule
DJIA  & 1.0000 & 0.2824 & 0.4201 & 0.3651 \\
GOLD  & 0.2824 & 1.0000 & 0.1565 & 0.1893 \\
BTC   & 0.4201 & 0.1565 & 1.0000 & 0.9329 \\
ETH   & 0.3651 & 0.1893 & 0.9329 & 1.0000 \\
\bottomrule
\end{tabular}
\end{table}

The covariance matrix $\Sigma$, given in Definition~\ref{def_multi_alfa_norm}, was estimated from the $\alpha$-standardized observations (daily returns) using the sample covariance estimator (Table \ref{tab:cov_matrix}). The corresponding Pearson correlation matrix was also calculated to describe the dependence structure between the transformed variables (Table \ref{tab1:corr_simple}).

\begin{table}[ht]
\centering
\caption{Estimated covariance matrix $\hat{\Sigma}$ obtained from $\alpha$-standardized data.}
\label{tab:cov_matrix}
\begin{tabular}{lrrrr}
\toprule
 & DJIA & GOLD & BTC & ETH \\
\midrule
DJIA & 1.0250 & 0.3135 & 0.4240 & 0.3927 \\
GOLD & 0.3135 & 1.0937 & 0.1975 & 0.2298 \\
BTC  & 0.4240 & 0.1975 & 1.0349 & 1.0092 \\
ETH  & 0.3927 & 0.2298 & 1.0092 & 1.1270 \\
\bottomrule
\end{tabular}
\end{table}

\begin{table}[H]
\centering
\caption{Pearson correlation matrix estimated from $\alpha$-standardized data.}
\label{tab1:corr_simple}
\begin{tabular}{lrrrr}
\toprule
 & DJIA & GOLD & BTC & ETH \\
\midrule
DJIA & 1.0000 & 0.2961 & 0.4116 & 0.3654 \\
GOLD & 0.2961 & 1.0000 & 0.1856 & 0.2070 \\
BTC  & 0.4116 & 0.1856 & 1.0000 & 0.9345 \\
ETH  & 0.3654 & 0.2070 & 0.9345 & 1.0000 \\
\bottomrule
\end{tabular}
\end{table}

The numerical results confirm that $\alpha$-standardization preserves the essential dependence structure of the original data while transforming the marginal distributions into an approximately Gaussian form. Consequently, the covariance matrix estimated from the transformed observations provides a suitable parameterization of the dependence structure in the multivariate $\boldsymbol{\alpha}$-normal model.
\end{exa}

\end{document}